\pdfoutput=1
\documentclass[prl,twocolumn,aps,superscriptaddress, longbibliography]{revtex4-2}
\usepackage{amsmath}
\usepackage{amssymb}
\usepackage{todonotes}
\usepackage[unicode=true,colorlinks=true,citecolor=blue,urlcolor=blue]{hyperref}
\usepackage{float}
\usepackage{bm}
\usepackage{setspace}
\usepackage{dsfont}
\usepackage{color}
\usepackage{epsfig}
\usepackage{lipsum}
\usepackage[normalem]{ulem}
\usepackage{physics}
\usepackage{comment}
\renewcommand {\phi}{{\varphi}}
\newcommand {\rmi}{{\rm i}}

\newcommand {\e}{{\rm e}}

\renewcommand{\addcontentsline}[3]{}%

\begin{document}
\onecolumngrid

\twocolumngrid
\title{Collective dissipation-coherence bound in strongly driven open quantum systems
}

\begin{abstract}
We study theoretically the Liouvillian spectrum $\{\lambda\}$ of an ensemble of strongly resonantly driven identical two-level atoms,  collectively coupled to an arbitrary bosonic reservoir at zero temperature. We prove  a global lower bound for the ratio between the correlation decay rate and the corresponding oscillation rate, $|\Re \lambda|/ |\Im \lambda|\ge \Gamma_0 /(8|\Omega|)$, where $-\Re \lambda$ is the decay rate, $\Im \lambda$ is the oscillation rate, $\Omega$ is the characteristic Rabi frequency amplitude and $\Gamma_0$ is the decay rate of an individual atom.
The bound is exact in the strong-driving limit and holds beyond the mean-field approximation, independent of the geometry of the ensemble, the driving phases, or the time-reversal symmetry. The bound  results from a non-commutativity of collective dissipation processes with the driving, and can be thought of as a thermodynamic uncertainty relation. {For the long-ranged coupling regime, the minimal bound may correspond to the topological dilute antiferromagnetic  order  for the globally longest-living correlations (Haldane phase) or to the Haldane phase domains  further diluted by incoherent spins.
}

 \end{abstract}
\author{Shira Barnoy Lapid}
\email{shira.barnoy-lapid@weizmann.ac.il}
\affiliation{Department of Physics of Complex Systems, Weizmann Institute of Science, Rehovot 7610001, Israel}

\author{Alexander N. Poddubny}
\email{poddubny@weizmann.ac.il}
\affiliation{Department of Physics of Complex Systems, Weizmann Institute of Science, Rehovot 7610001, Israel}

\maketitle

{\it Introduction.}
Dissipative and dispersive response in both classical and quantum systems are closely related, with the Kramers-Kronig relationships and the fluctuation-dissipation theorem being the notable examples. One more example of such relationships has recently been proposed for classical systems described by the rate equations --- the ratio between the decay rate and the oscillation rate of the classical correlations is above a certain limit, or, alternatively, the coherence of the oscillations is below a certain value, termed a dissipation-coherence bound~\cite{Barato_2017}. 
A simple interpretation of the bound at the mean-field level follows  from a  Fokker-Planck (or diffusion) equation  for the probability distribution of  the  phase rotating with the externally imposed frequency $\Omega$: $\partial_t \rho=\Omega \partial_\varphi \rho+D\partial^2_{\phi}\rho$, with $D$ being the diffusion coefficient. The phase diffusion leads to the parabolic spectral bound 
for the harmonics $\rho\propto \exp(\rmi M\varphi+\lambda_M t)$, $|\Re \lambda_M|\gtrsim |\Im \lambda_M|^2D/\Omega^2$. Such parabolic bounds have been proposed for limit cycles in Dicke-type collective quantum spin models with all-to-all couplings and proved at the mean field level~\cite{Dutta_2025}.  On the other hand, the fixed points in the phase space of the collective models~\cite{Iemini2018,Ribeiro_2019,Rowlands_2018} lead to the wedge-like spectrum $|\Re \lambda_M|/|\Im \lambda_M|\ge const$ \cite{nemeth2026analyticalsolutionboundarytime,liu2025boundarytimecrystalsmeanfield}. In stochastic thermodynamics, the spectral bounds have been put forward as well  \cite{Ohga_2023,Santolin_2025,nagayama2026dualitydissipationcoherencetradeoffthermodynamic,Kolchinsky_2026}.
In the previous work \cite{Shi2025} from our group, the dissipation-coherence bound for the Liouvillian spectrum $|\Re \lambda|/ |\Im \lambda|\ge const$ has been algebraically proved for a one-dimensional (1D) array of two-level atoms, coupled to a waveguide and strongly driven with a resonant electric field characterized by the Rabi frequency $\Omega$. Numerical calculations for few-atom arrays in free space hinted at a possibility of generalization. However, the algebraic proof in Ref.~\cite{Shi2025} relied on the study of spectral theory of weighted Laplacians in simplicial complexes and ranked posets, and did not allow one to draw any rigorous conclusions about whether any spectral bounds existed beyond the 1D model.

The problem of a global spectral bound for the correlation lifetime in a general driven open quantum system  remains, to the best of our knowledge, unsolved. Given such a bound, it is also unclear which systems approach it, how fast and why.
In this Letter, we consider the Liouvillian spectrum $\{\lambda\}$ characterizing the time-dependent correlations of arrays of strongly-driven two-level atoms coupled to a general reservoir at zero temperature. Then, we prove a universal spectral bound independent of the number of atoms.
{When analyzing the longest-living correlations approaching the bound, we found out that in the long-ranged waveguide-mediated  coupling regime, the longest living correlations, approaching the bound, can have  topologically nontrivial diluted antiferromagnetic order for emerging spin-1, that is, the Haldane phase~\cite{AKLT,Haldane1983}. There may also exist incoherently  diluted spin-1 phases we were not aware of in the literature. This provides an unexpected connection between the driven-dissipative many-body quantum optics setups and the exotic quantum condensed matter phases.}

\begin{figure}[b!]
\centering\includegraphics[width=0.4\textwidth]{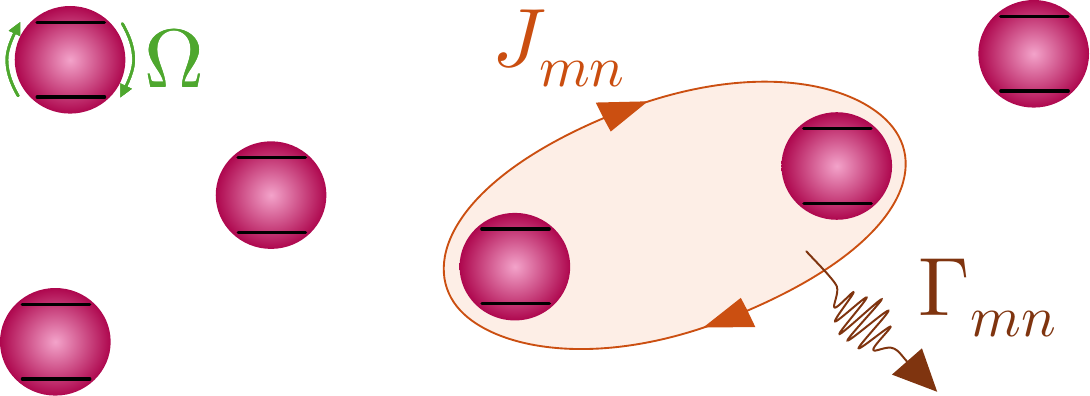}
\caption{
Schematic illustration of an array of two-level atoms strongly-driven with Rabi frequency $\Omega$, coupled to the environment. Dispersive and dissipative coupling terms
$J_{mn}$ and $\Gamma_{mn}$ are indicated.}
\label{fig:schematics}
\end{figure}

Our  main result is the global lower-bound
\begin{equation}\label{eq:bound}
{|\Re \lambda|}\ge \frac{\Gamma_0 |M|}{4},\quad M=\frac{\Im \lambda}{2|\Omega|}\:,
\end{equation} where $\Gamma_0$ is the decay rate of an individual two-level atom (all atoms identical), $|\Omega|\gg\Gamma_0$ (strong-driving limit) and $M$ is to be proven an integer quantum number. The spectral bound Eq.~\eqref{eq:bound} holds for general open systems of a very broad class of arbitrary zero-temperature reservoirs with multiple dissipation channels, described by the Gorini-Kossakowski-Sudarshan-Lindblad master equation \cite{breuer2002theory,Blais2013,Caneva_2015,pichler2015quantum}: 
\begin{align}
    \mathcal{L}\rho &=  -\rmi[H_{\rm I} + H_{\rm II}, \rho] + \mathcal{Q}\rho,\quad 
    \mathcal{Q}\rho=    
    \sum_{m,n=1}^N \Gamma_{mn}\mathcal{D}[\sigma_n,\sigma_m]\rho,
    \nonumber \\ 
    &\mathcal{D}[\sigma_n,\sigma_m]\rho\equiv 
    \sigma_n^{\vphantom{\dagger}} \rho \sigma_m^\dag
    - \frac{1}{2} \{ \sigma_m^\dag \sigma_n^{\vphantom{\dagger}}, \rho \}\:,\label{eq:master}
\end{align}
where $[a,b]=ab-ba$ is the commutator, 
 $\{\sigma_m^\dag \sigma_n^{\vphantom{\dagger}}, \rho\}\equiv 
\sigma_m^\dag \sigma_n^{\vphantom{\dagger}}\rho+\rho\sigma_m^\dag \sigma_n^{\vphantom{\dagger}}$, $\Gamma_{mn}$ is the collective dissipation matrix and the Hamiltonian is
\begin{align}
    H_{\rm I} &= - |\Omega| \sum_{n=1}^{N}(  \e^{\rmi \theta_n} \sigma_n^\dagger +\e^{-\rmi \theta_n}\sigma_n)  \:, \\
    H_{\rm I\!I} &= \sum_{m,n=1}^N J_{mn}\sigma_m^\dagger \sigma_n^{\vphantom{\dagger}}\:, \nonumber
\end{align}
with $J_{mn}=J_{nm}^*$ being the dispersive coupling matrix. Individual dissipation is assumed to be the same for all atoms, $\Gamma_{nn}=\Gamma_0 $ for all $n$. All atoms are driven with Rabi frequency of the same amplitude $\Omega$, with the driving phases $\theta_n$ allowed to be arbitrary. The operators $\sigma_n,\sigma_n^\dag$ are the usual lowering and raising operators acting in the basis of the ground $|g_n\rangle$ and excited $|e_n\rangle$ states of the $n$-th atom, $\sigma_n|e_n\rangle=|g_n\rangle$, $\sigma_n^2=0$. The Liouvillian spectrum $\{\lambda\}$ describing the eigenstates of the Liouvillian superoperator $\mathcal{L}$, being the time-dependent correlations, is obtained via $\partial_t\rho=\mathcal{L}\rho$~\cite{Lindblad1970}.

Importantly, as the matrix $\Gamma_{mn}$ is not diagonal, the dissipation is inherently collective, that is, it can involve both constructive and destructive interference for the emission from the atoms into the reservoir, both superradiance and subradiance. {
The property of time-reversal asymmetry, associated with persistent currents emerging in the presence of a magnetic field, can be intuitively considered a plausible source for suppression of collective dissipation of two-level emitters into a photonic reservoir~\cite{Nonreciprocity2022}. Thus, one could have expected the bound Eq.~\eqref{eq:bound} to be lower when the dissipation matrix satisfies $\Gamma_{mn}\ne \Gamma_{nm}$ and the time-reversal symmetry is broken. This intuition turns out to be incorrect --- the limit Eq.~\eqref{eq:bound} still holds for a general $\Gamma_{mn}=\Gamma_{nm}^*$ matrix.}

To the best of our knowledge, this is the first general expression for the dissipation-coherence bounds  beyond the mean field level. Next, we present the derivation,
identify the obstacles to reach the spectral bound exactly for all $M$ and 
suggest concrete geometries approaching the bound.  

\begin{figure*}[t!]
\centering\includegraphics[width=0.9\textwidth]{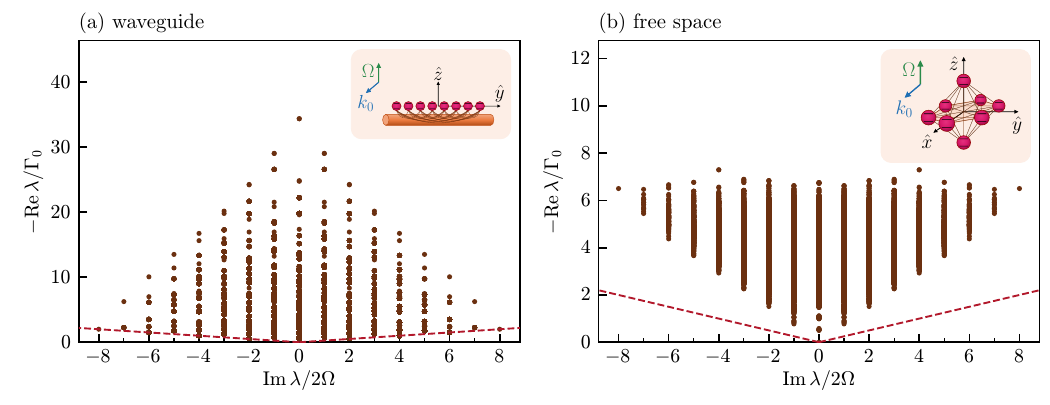}
\caption{Liouvillian spectra $\{\lambda\}$ of Eq.~\eqref{eq:master} for $N=8$ atoms, $|\Omega|=100\,\Gamma_0$ under plane-wave drive along $x$, Eq.~\eqref{eq:em-geom} in the End Matter.
(a) Atoms with period $d$ along a waveguide, Eq.~\eqref{eq:em-G1D}, $k_0d=\pi$.
(b) Hexagonal bipyramid in free space, Eqs.~\eqref{eq:em-G3D} and \eqref{eq:em-geom}, dipoles along $z$, $k_0d=\pi$.
Insets show the geometries of the array, the drive wave vector $k_0$ and the polarization of the drive. Dashed lines illustrate the limit Eq.~\eqref{eq:bound}.
}
\label{fig:spectrum}
\end{figure*}

{\it Quantum collective dissipation-coherence bounds}.

We start by reformulating the Liouvillian using the eigenbasis of the driving operator $H_{\rm I}$, which after the gauge transform $\widetilde{\sigma}_n\equiv\sigma_n\e^{-\rmi\theta_n}$ can be rewritten in terms of the spin along the $x$ direction:
\begin{align}
H_{\rm I}&=|\Omega|\sum_{n=1}^Ns_x^n,\quad s_x^n\equiv-\left(\widetilde{\sigma}^{\dagger}_n+\widetilde{\sigma}_n\right).
\end{align}
Defining the states with effective spin right and spin left in the $x$ direction, $|1_n\rangle=\frac{1}{\sqrt{2}}\left(|g_n\rangle+|e_n\rangle\right)$ and $|0_n\rangle=\frac{1}{\sqrt{2}}\left(|g_n\rangle-|e_n\rangle\right)$ respectively, the eigenstates of the spin-x operator are $s_x^n|1_n\rangle=-|1_n\rangle$ and $s_x^n|0_n\rangle=|0_n\rangle$ such that the eigenvalues of the driving Hamiltonian are proportional to total spin in the $x$ direction. Representing a direct product state $|w\rangle$ (e.g. $|10\rangle=|1\rangle\otimes|0\rangle$) with an $N$-bit binary word $w$ (e.g. $01$), $w_n$ being the value of the $n$-th bit, we have
$H_{\rm I}|w\rangle=|\Omega| \lambda^w_x|w\rangle$ with the total spin-$x$ for a $w$ binary word defined as $\lambda_x^w\equiv\sum_{n=1}^N(-1)^{w_n}$.
Next, it is convenient to rewrite the basis for the Liouvillian space using density matrices written in terms of binary words $\rho=|w\rangle\langle w'|$.
In this basis we can write $-\rmi [H_{\rm I},\rho]=2\rmi|\Omega| M\rho$, where
$M=(\lambda_x^{w'}-\lambda_x^w)/2=\sum_{n=1}^N(w_n-w'_n)$. In the strong-driving limit, $\Omega \gg \Gamma_0$, one can consider 
the whole Liouvillian Eq.~\eqref{eq:master} as a block-diagonal matrix, where subspaces $\{\rho_i\}\equiv\{|w\rangle\langle w'|\}$ are identified with the quantum number $M$. Namely, due to second-order degenerate perturbation theory, off-diagonal couplings with $M\ne M'$ are negligible, $\Delta M=M-M'\simeq0$.

Following from the Bendixson inequality \cite{Bendixson1902}, the real part of the Liouvillian eigenvalues, $\Re\lambda$, is determined solely by the Hermitian part of the dissipator matrix $\mathcal{Q}$. The superoperator
$-\rmi[H_{\mathrm{II}},\cdot]$ is anti-Hermitian, 
namely
$\left(-\rmi[H_{\mathrm{II}},\cdot]\right)+\left(-\rmi[H_{\mathrm{II}},\cdot]\right)^{\ddagger}=0$\:. Thus, its contribution to $\Re\lambda$ is exactly zero. The superoperator $-\rmi[H_{\mathrm{I}},\cdot]$ has purely imaginary eigenvalues, and so $\Re\lambda$ is determined by the Hermitian part of the superoperator $\mathcal{Q}$ in the $M$-subspace.
The spectral bound Eq.~\eqref{eq:bound} for the real part of the eigenvalues 
$\lambda$ then should follow from the matrix
\begin{equation}
    \widetilde{\mathcal{Q}}[\rho]\equiv \frac{1}{2}\left[\left(\mathcal{Q}+\mathcal{Q}^{\dagger}\right)[\rho]\right]\Bigg|_{\Delta M=0}\:,
\end{equation}
describing the Hermitian part of the $\Delta M=0$ reduced dissipation superoperator.
Introducing the positive semi-definite (i.e. real and symmetric) matrix $\widetilde{\Gamma}_{mn}\equiv\Re\left({\Gamma_{mn}\e^{-\rmi(\theta_m-\theta_n)}}\right)$ and the lowering and raising operators for the $n$-th atom in the $\{|1\rangle,|0\rangle\}$ basis, $j_x^n\equiv|0_n\rangle\langle1_n|$ and ${j_x^n}^{\dagger}\equiv|1_n\rangle\langle0_n|$, one can define the following superoperators for $M\ge0$ and the $n$-th atom ($n=1,\dots,N$):
\begin{equation}
\mathcal{B}_n\equiv\frac{1}{2}\text{ad}_{{j_x^n}^{\dagger}},\quad\text{ad}_A(\rho)\equiv[A,\rho],
\end{equation}
so that $\mathcal{B}_n^{\dagger}$ is the Hilbert-Schmidt adjoint, $\mathcal{B}_n^{\dagger}\equiv\frac{1}{2}\text{ad}_{{j_x^n}}$. Then one can rewrite the matrix $\widetilde{\mathcal{Q}}$:
\begin{align}
\widetilde{\mathcal{Q}}&=-\frac{1}{2}\sum_{m,n=1}^N\widetilde{\Gamma}_{mn}[\mathcal{B}_m,\mathcal{B}_n^{\dagger}]-2\mathcal{C}^T\widetilde{\Gamma}\mathcal{C}-\mathcal{B}^{\dagger}\widetilde{\Gamma}\mathcal{B}, \nonumber\\
&\mathcal{C}_n\equiv[\mathcal{B}_n,\mathcal{B}_n^{\dagger}].
\end{align}

Our main result is that the spectrum of the $-\widetilde{\mathcal Q}$ matrix has a nonzero lower-bound which depends solely on the quantum number $M$ and the individual decay rate $\Gamma_0$. Due to $\widetilde{\Gamma}$ being positive semi-definite, one has: 
\begin{align}
&\mathcal{C}^T\widetilde{\Gamma}\mathcal{C}\succeq0,\quad\mathcal{B}^{\dagger}\widetilde{\Gamma}\mathcal{B}\succeq0, \nonumber\\
&\sum_{m,n=1}^N\widetilde{\Gamma}_{mn}[\mathcal{B}_m,\mathcal{B}_n^{\dagger}]\rho=\frac{\Gamma_0|M|}{2}\rho,
\end{align}
so that the real part of the Liouvillian eigenvalues is bounded from below according to
\begin{equation}
-\widetilde{\mathcal{Q}}\succeq\frac{\Gamma_0|M|}{4}.
\end{equation}
For $\Im \lambda= 2|\Omega| M$, which holds for strong driving, we recover Eq.~\eqref{eq:bound}.

The superoperator $\mathcal{B}_n$ is defined differently for $M>0$ and $M<0$, as it is an effective raising or lowering operator of the quantum number $M$, depending on its sign. For $M<0$ one has $\mathcal{B}_n\equiv\frac{1}{2}\text{ad}_{{j_x^n}}$ as $\mathcal{B}_n$ now accounts for dissipation in the $-x$ direction, and the lower-bound is correspondingly $|\Re \lambda|\ge-\frac{\Gamma_0 M}{4}$.

{\it The bound as unbalanced loss.}
The spectral bound can be interpreted as a reservoir-mediated sum of the uncertainty relation:
\begin{equation}\label{eq:uncertainty}
[\mathcal{B}_m,\mathcal{B}_n^{\dagger}]=-\frac{\delta_{mn}}{4}\text{ad}_{s_x^n},
\end{equation}
where $\mathcal{B}_n$ is defined for $M\ge0$. The commutation relation Eq.~\eqref{eq:uncertainty} describes an inherent self-interaction of the $n$-th atom in the array, which is present for a correlation $\rho_n$ satisfying $w_n\not=w'_n$. Such an atom undergoes dissipation only in one of the $\pm x$ directions, namely, its loss to the environment has a well-defined direction. Collectively, the matrix $\rho$ displays dissipation in a preferred direction which corresponds to the quantum number $M$ characteristic of its $M$-subspace. 

\begin{figure*}[t!]
\centering\includegraphics[width=0.85\textwidth]{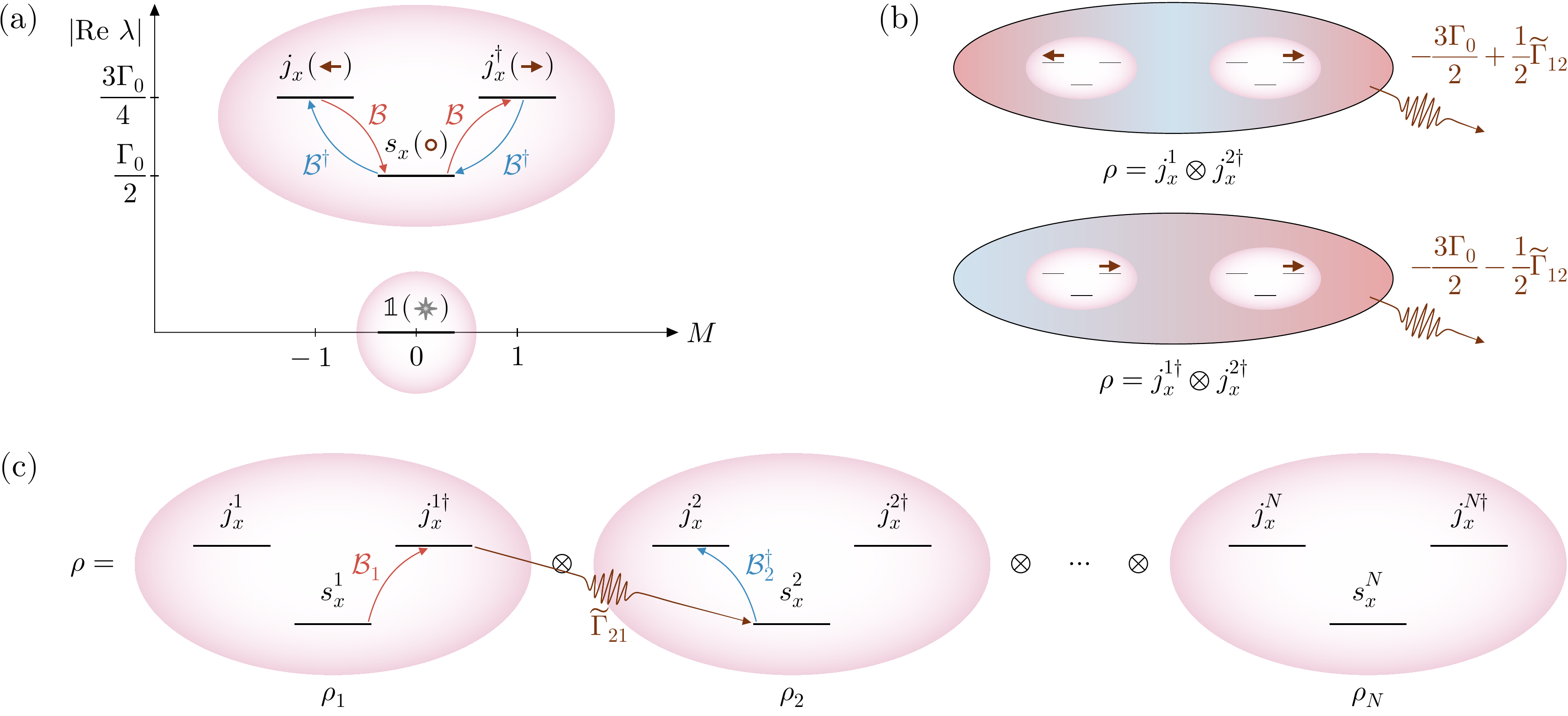}
\caption{Connection of strongly driven two-level atoms to spin-1 chains. (a) Schematic illustration of the absolute decay rate of a single atom versus the corresponding eigenstate correlation, or alternatively of the $n$-th atom excluding interactions with other atoms. Operators $j_x,\ s_x,\ {j_x}^{\dagger}$ and $\mathds{1}$ are eigenstates of ${\widetilde{\mathcal{Q}}}$ with $M$ values of $-1,\ 0,\ 1$ and $0$ respectively, while in general $M\equiv\sum_n^Nw_n-w'_n$ for an $N$-atom array. The $\mathds{1}$ correlation is decoupled, resulting in an effective three-correlation atom. (b) Examples of collective decay rates of destructive (top) and constructive (bottom) collective eigenstates of the diagonal interaction operator $\sum_{n=1}^2\widetilde{\mathcal{Q}}_n-2\sum_{m\not=n}^2\widetilde{\Gamma}_{mn}\mathcal{C}_m\mathcal{C}_n$, for an array of two atoms. (c) A demonstration of reservoir-mediated interactions that arise in a collective Liouvillian eigenstate $\rho$ composed of $N$ individual ${\tilde{\mathcal{Q}}}_n$ eigenstates for each atom $n\in N$, each denoted by $\rho_n$. An example is displayed for a spin-$x$ exchange interaction between $\rho_1$ and $\rho_2$. The collective decay rate of $\rho$ is unspecified, as the correlations are unspecified. The $\mathds{1}_n$ correlations are absent, as they are decoupled.
}
\label{fig:explanation}
\end{figure*}

{\it The dissipation dynamics as spin-chains.}
To better understand the dissipation interactions that arise in the strong-driving limit, one can rearrange the $\widetilde{\mathcal{Q}}$ matrix in the following way:
\begin{align}
&\widetilde{\mathcal{Q}}_n\equiv-\frac{\Gamma_0}{2}[\mathcal{B}_n,\mathcal{B}^{\dagger}_n]-2\Gamma_0\mathcal{C}_n^2-\Gamma_0\mathcal{B}_n^{\dagger}\mathcal{B}_n,\\
&\widetilde{\mathcal{Q}}=\sum_{n=1}^N\widetilde{\mathcal{Q}}_n-2\sum_{m\not=n}^N\widetilde{\Gamma}_{mn}\mathcal{C}_m\mathcal{C}_n-\sum_{m\not=n}^N\widetilde{\Gamma}_{mn}\mathcal{B}_m^{\dagger}\mathcal{B}_n.
\end{align}
The matrix $\widetilde{\mathcal{Q}}_n$ describes the individual decay of the correlation $\rho_n$ of the $n$-th atom, given a Liouvillian correlation $\rho=\prod_{n=1}^N\rho_n$. A correlation $\rho_n$ is represented in an eigenbasis of $2\times2$ matrices in the binary basis, $\{j_x^n,\ s_x^n,\ {j_x^n}^{\dagger},\ \mathds{1}_n\}$, where each eigenmatrix corresponds to a spin-$x$ of $-1,\ 0,\ 1$ and $0$ respectively. In Fig.~\ref{fig:explanation}(a) one can see that the identity matrix $\mathds{1}_n=|0_n\rangle\langle0_n|+|1_n\rangle\langle1_n|$ is a decoupled ``ground state'' of the matrix $\widetilde{\mathcal{Q}}_n$, namely, the $n$-th atom cannot decay into $\mathds{1}_n$ from any other correlation, and once it corresponds to $\mathds{1}_n$, the atom exhibits zero decay rate. $\mathds{1}_n$ satisfies $\mathcal{B}_n[\mathds{1}_n]=\mathcal{B}^{\dagger}_n[\mathds{1}_n]=0$, thus it is also decoupled from correlations of other atoms. Therefore, an open quantum system of two-level atoms in the strong-driving limit can be considered as an array of effective three-correlation atoms interacting via the reservoir. All atoms that do not correspond to a spin-$x$ of $0$ contribute to a collective decay rate either destructively or constructively, as presented in an example in Fig.~\ref{fig:explanation}(b). All effective three-correlation atoms undergo two types of spin-$x$ exchange interactions, one of which is demonstrated in Fig.~\ref{fig:explanation}(c).

Taking into account all possible subsets of $\{1,\dots,N\}$ with a minimum of $M$ elements required for a correlation $\rho$ in a $M$-subspace, one can map the subsystem of all atoms that do not correspond to the identity matrix to a spin-chain of the following type:
\begin{align}\label{eq:spin-chain}
\widetilde{\mathcal{Q}}&=\sum\limits_{\mathcal A\subseteq\{1,\ldots, N\}}\widetilde{\mathcal{Q}}_\mathcal{A},\\ 
{\widetilde{\mathcal{Q}}_\mathcal{A}}&{}\mathrel{=}{-\frac{\Gamma_0}{4}
\sum\limits_{n\in \mathcal A}
S_z^{n}
\;-\; \frac{1}{4}\sum_{m,n\in \mathcal A} \widetilde{\Gamma}_{mn}( 2S_z^{m} S_z^{n}
+S_-^{m}S_+^{n})}\:,\label{eq:spin-chain-A}
\end{align}
where {$\boldsymbol{S}=(S_x,S_y,S_z)$} is the traditional spin-$1$ operator in the $m_s=\{-1,\ 0,\ 1\}$ basis{, and $S_\pm=S_x\pm iS_y$}.
Here, each correlation $\rho_n,\ n\in\mathcal{A}$ is represented in the truncated eigenbasis $\{j_x^n,\ \tilde{s}_x^n,\ {j_x^n}^{\dagger}\}$ where $\tilde{s}_x^n\equiv\frac{i}{\sqrt{2}}s_x^n$. Such a subsystem which lacks the decoupled identity matrix ``ground state'' $\mathds{1}_n$ satisfies $\mathcal{B}_n=\frac{i}{2}S_+^n,\ \mathcal{B}_n^{\dagger}=-\frac{i}{2}S_-^n$ and $[\mathcal{B}_n,\mathcal{B}_n^{\dagger}]=\frac{1}{2}S_z^n$ for the spin-$1$ definitions of $S_{\pm}$ and $S_z$. Having the $x$ direction mapped to the $z$ direction associated with $S_z$, the lower-limit can be described as $\frac{\Gamma_0}{4}\sum_{n\in\mathcal{A}}S_z^n$ or $\frac{\Gamma_0}{8}\sum_{n\in\mathcal{A}}[S_+^n,S_-^n]$. The second term in Eq.~\eqref{eq:spin-chain-A}   describes  reservoir-mediated spin exchange between the atoms $n$ and $m$. 
In systems with Dicke-type all-to-all coupling to the reservoir,   
this model can be reduced to the superspin representation of the Liouvillian superoperator \cite{nemeth2026analyticalsolutionboundarytime}.
There, $\Gamma_{mn}=\Gamma_0$ for all $m,n$, so the decay rates are limited by $\Gamma_0(|M|+2M^2)/4$ rather than our lower bound $\Gamma_0|M|/4$.

{\it Spin phases.}

\begin{figure}[t!]
\centering\includegraphics[width=0.48\textwidth]{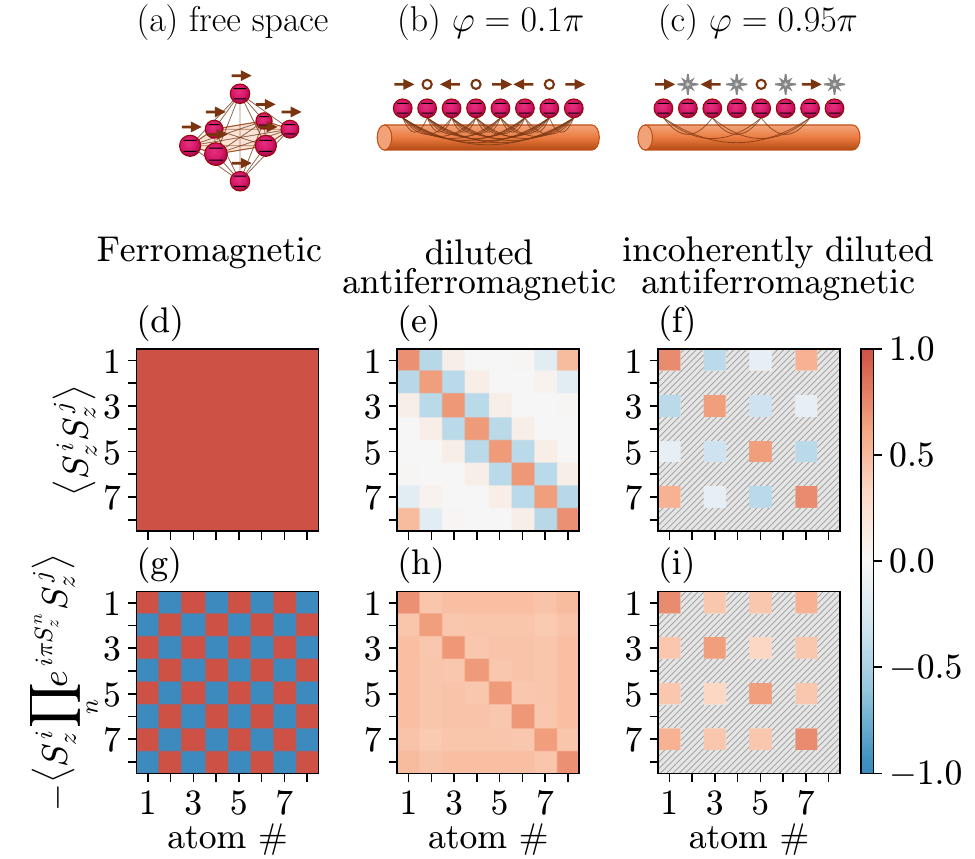}
\caption{Spin-spin correlations for various arrays.
(a)--(c) Schematics of several $N=8$-atom arrays and their spin configurations. 
Horizontal arrows denote $S_z=\pm1$ and circles $S_z=0$.
(a) Hexagonal bipyramid in free space, $M=8$, corresponding to Fig.~\ref{fig:spectrum}(b).
(b), (c) Slowest $M=1$ modes of Eq.~\eqref{eq:cos} for $\{N,\varphi\}=\{8,0.1\pi\}$ and $\{8,0.95\pi\}$.
(d)--(f) Spin-spin and (g)--(i) string correlations, for the corresponding configurations, at $|\Omega|=100\,\Gamma_0$.
Hatched gray entries in (f,i) and gray roses in (c) correspond to incoherent atoms in fully mixed states.
}
\label{fig:phases}
\end{figure}

Figure~\ref{fig:phases} illustrates several characteristic spin-spin correlations for different atom arrangements. The first column corresponds to the same bipyramid array of $N=8$ atoms that has already been analyzed in Fig.~\ref{fig:spectrum}. We show the spin order for the eigenvector of the Lindblad master equation with $M=8$ at the edge of the spectrum in Fig.~\ref{fig:spectrum} with the largest $\Im \lambda$.
Figure~\ref{fig:phases}(d) presents the calculated spin-spin correlations for this eigenstate. The homogeneous red color in the correlation map means that all spins are aligned along the direction $x$, that is parallel to $\boldsymbol{k}_0$. This is a regular ferromagnetic order. Our numerical calculations indicate that  ferromagnetic and antiferromagnetic correlations are typical for the free-space atom arrays unless the inter-atom spacing gets down to the nonphysical values, smaller than the light wavelength by one-two orders of magnitude, which seems unrealistic for state-of-the-art experimental trapped atom arrays~\cite{Rui2020}. The correlations become more peculiar when the arrays have retarded all-to-all couplings, with
\begin{equation}\label{eq:cos}
\widetilde\Gamma_{mn}=\Gamma_0\cos[\varphi(m-n)]\:.
\end{equation}
This corresponds to atoms periodically spaced along a one-dimensional waveguide~\cite{poddubny2023RevModPhys}. Here 
$\varphi=\omega_0d/c$ is the dimensionless period of the array. The waveguide-coupled array can realize topologically nontrivial order for the longest-living oscillating correlations. Such order naturally happens for the low values of $M=0,\pm 1$ and results from the spin frustration.

To illustrate the origin of the frustration we note that for  $|M|>1$ the bound Eq.~\eqref{eq:bound} can be satisfied by a 
product-type Liouvillian eigenstate of type
\begin{equation}\label{eq:rhoS}
    \rho_{\mathcal A}=\prod\limits_{m\in \mathcal{A}}j_x^{m,\dag}
    \prod\limits_{m \not\in \mathcal{A}} \mathds{1}_m
\end{equation}
where $\mathcal A$ is a subset of $\{1\ldots N\}$ with exactly $M$ elements satisfying
\begin{equation}\label{eq:cancelling}
    \langle \widetilde \Gamma\rangle_{\mathcal A}= \sum_{m\in \mathcal A}\e^{\rmi \phi_m}=0\:.
\end{equation}
In other words, Eq.~\eqref{eq:rhoS} corresponds to $M$ spins along $x$ and the rest being in the incoherent state. 
We remind that here $x$ is the real space direction that is mapped to $z$ in the definition of $\boldsymbol{S}$, Eq.~\eqref{eq:spin-chain-A}.
Due to the condition Eq.~\eqref{eq:cancelling},
the second term of the effective Hamiltonian $\widetilde{\mathcal{Q}}_\mathcal{A}$ in Eq.~\eqref{eq:spin-chain-A} written in the spin-1 convention, quadratic in spin operators, cancels out, while the first term $\propto S_z$ gives exactly  the bound $\Gamma_0|M|/4$.
For example, for $M=2$ one can have $\mathcal A=\{1,2\}$, with $\phi_1=0$ and $\phi_2=\pi$, and the opposite  phases enable
$\sum_{m,n=1}^2\widetilde \Gamma_{mn}=0$. This  is a universal  way to construct the $\widetilde \Gamma$   matrix saturating the bound for any $|M|> 1$ by a spin product state Eq.~\eqref{eq:rhoS}. However, it naturally breaks down at $M=1$ --- it takes at least two sites to mutually destructively interfere and suppress the dissipation. The condition Eq.~\eqref{eq:cancelling} cannot be satisfied for $\mathcal A$ containing a single spin.

This means that the system has an inherent frustration for low absolute values of $M$ that forces a nontrivial order.  To show this, we present in Fig.~\ref{fig:phases}(e)  the usual spin-spin correlator for the longest-living Liouvillian eigenstate with $M=1$ of the waveguide-coupled array with $\varphi=0.1\pi$. Comparing with the free-space case,  Figure~\ref{fig:phases}(d), we clearly see that there is no ferromagnetic order in the waveguide-coupled array. If we were to analyze only the usual spin-spin correlations, we would conclude that there is only a short-range antiferromagnetic order,
$\langle S^j_zS_z^{j+1}\rangle<0$. However, Fig.~\ref{fig:phases}(h) shows that this state has a hidden dilute antiferromagnetic order, characteristic of the topologically nontrivial Haldane phase, and characterized by the nonvanishing string correlation function
$\bigl\langle S_z^i\prod_{i<n<j}\exp(\rmi\pi S_z^n)S_z^j\bigr\rangle$.
Similar to the celebrated Affleck-Kennedy-Lieb-Tasaki (AKLT)  model~\cite{AKLT}, it can be represented in the form of  a matrix product operator~\cite{Temme_2010,SCHOLLWOCK201196} with the bond dimension $2$ and area law entanglement.  
This order is schematically illustrated in Fig.~\ref{fig:phases}(b).
It can be understood as a superposition of configurations with alternating spin projection  $1$ and $-1$
(with $1$ always followed by $-1$ and vice versa, as in a usual antiferromagnet), diluted by some amount of atoms with spin projection equal to $0$. 
Thus, the dissipative correlations in strongly driven atom arrays, coupled to the waveguide, can naturally prepare topologically nontrivial matrix product operators.

The state in the second column in Fig.~\ref{fig:phases} corresponds to all  atoms carrying nonzero spin coherence. It is an eigenstate of the {effective Hamiltonian} Eq.~\eqref{eq:spin-chain} with the set $\mathcal A$ being the full array, $\mathcal A=1\ldots N$. The situation can be even more interesting for other values of $\varphi$, for example, $\varphi=0.95\pi$, corresponding to the third column in Fig.~\ref{fig:phases}. 
There, the Haldane phase is realized over the set  $\mathcal A$ including only four atoms out of eight, $A=\{1,3,5,7\}$. The remaining four atoms are in fully mixed incoherent states. Another degenerate combination of $\mathcal A=\{2,4,6,8\}$ is also possible. We term this an incoherently diluted antiferromagnetic order, where the spin projections $+1$ and $-1$ are diluted not only by some  amount of spin with zero projection in between, as in a usual Haldane phase, but also by incoherent spins. We have specifically chosen the value of 
$\varphi$ where the coherent spins do not form a connected set. This spin order can also be seen as spatially distributed domains of the Haldane phase, that are mutually coherent, and interleaved with some amount of incoherent spins. 

{\it Summary and outlook}.
To summarize, we  put forward a rigorous lower bound for the decay rates of the quantum correlations in the strongly driven array of two-level atoms (or spins 1/2), coupled to the general reservoir at low temperature. The bound applies to generic open quantum setups with strong driving and  collective dissipation.  The longest-living correlations can have  diluted antiferromagnetic topological order or 
even an incoherently diluted antiferromagnetic order, demonstrating the richness of many-body physics in driven-dissipative systems with long-ranged coupling.
A more  detailed study of possible many-body spin configurations, with interplay of coherent and incoherent spin orders, is out of the scope of this work. One natural question is  how this kind of long-time dissipative dynamics in simple real-life quantum optics setups can prepare topologically nontrivial ordered correlations with even stronger entanglement than the Haldane phase. 

These results can be potentially generalized to even more complicated quantum thermodynamics setups, such as higher spins, more complicated driving, thermal, squeezed, or non-Markovian reservoirs. For example, the squeezed reservoir would lead to the modified jump operators~\cite{Puri1990}, commuting with the driving, which should lower the bounds.  Three-level atom arrays do demonstrate long-living correlations at finite driving, but whether this is related to the different level structure or the finite driving strength, is not clear to us at the moment~\cite{Russo_2025}.

{\it Acknowledgments.---} We acknowledge useful discussions with { Ran Tessler and  Jiaming Shi.}
This work has been supported by the ISF-DFG grant 1694/25.
ANP acknowledges support by the Center  for New Scientists at the Weizmann Institute of Science and by Sir Charles Clore Prize for Outstanding Appointment as Senior Scientist.

Our spectral bound Eq.~\eqref{eq:bound}, the Liouvillian decomposition and the connection to spin chains, have been obtained without the use of generative AI. We have used generative AI (latest Anthropic and Open AI models) to
run some numerical calculations for larger atom arrays at the very last stage of the work.

\clearpage
\section*{End Matter}
Here we present some details behind the calculations in the main text.

For an array of atoms in free space with dipole transition matrix elements along the $z$ direction, 
considered in Fig.~\ref{fig:spectrum}(b)
and  Fig.~\ref{fig:phases}(a),
the matrices $J_{mn}$ and $\Gamma_{mn}$
are given by
\begin{equation}\label{eq:em-G3D}
\begin{aligned}
\Gamma_{mn}&=\tfrac32\Gamma_0\Bigl[(1-\eta)\frac{\sin\varphi}{\varphi}+(1-3\eta)\Bigl(\frac{\cos\varphi}{\varphi^2}-\frac{\sin\varphi}{\varphi^3}\Bigr)\Bigr],\\
J_{mn}&=-\tfrac34\Gamma_0\Bigl[(1-\eta)\frac{\cos\varphi}{\varphi}-(1-3\eta)\Bigl(\frac{\sin\varphi}{\varphi^2}+\frac{\cos\varphi}{\varphi^3}\Bigr)\Bigr].
\end{aligned}
\end{equation}
 where $\varphi=k_0|\bm r_m-\bm r_n|$, and $\eta=[\hat{z}\cdot(\bm r_m-\bm r_n)]^2/|\bm r_m-\bm r_n|^2$~\cite{Lehmberg}.

The geometries and the drive for the three-dimensional atom array in Figs.~\ref{fig:spectrum} and~\ref{fig:phases} are given by
\begin{equation}\label{eq:em-geom}
\begin{aligned}
&\text{chain: }\bm r_n=(0,(n-1)d,0),\quad n=1,\ldots,8,\\
&\text{bipyramid: }\bm r_n=d\Bigl(\cos\tfrac{\pi(n-1)}3,\sin\tfrac{\pi(n-1)}3,0\Bigr),\ n\le6,\\
&\qquad\bm r_7=(0,0,d),\quad\bm r_8=(0,0,-d), \text{ and }
\theta_n=k_0x_n\:.
\end{aligned}
\end{equation}

For the one-dimensional setup, atoms coupled to the waveguide, corresponding to Fig.~\ref{fig:spectrum}(a) and Fig.~\ref{fig:phases}(b,c)
we have instead \cite{poddubny2023RevModPhys}
\begin{equation}\label{eq:em-G1D}
\Gamma_{mn}=\Gamma_0\cos(k_0|y_m-y_n|),\quad J_{mn}=\tfrac12\Gamma_0\sin(k_0|y_m-y_n|).
\end{equation}

\end{document}